%% file: root.tex
\documentclass[letterpaper, 10 pt, conference]{ieeeconf}  

\IEEEoverridecommandlockouts                              

\usepackage{siunitx}
\usepackage{cite} 

\usepackage[hidelinks, bookmarks=false]{hyperref}

\usepackage{graphicx}
\usepackage{mathptmx} 
\usepackage{amsmath}  
\usepackage{amssymb}  
\usepackage{booktabs}

\usepackage{tikz}
\usetikzlibrary{arrows.meta,decorations.markings}
\usepackage{pgfplots}
\pgfplotsset{compat=1.18}
\input{figures/lcss_style.tex}

\usepackage{amsthm}  
\newtheorem{theorem}{Theorem}

\newtheorem{proposition}[theorem]{Proposition}

\newtheorem{conjecture}[theorem]{Conjecture}
\newtheorem{assumptionx}[theorem]{Assumption}
\theoremstyle{definition}
\newtheorem{definition}[theorem]{Definition}
\theoremstyle{remark}
\newtheorem{remark}[theorem]{Remark}

\let\labelindent\relax
\usepackage{enumitem}

\DeclareMathOperator{\sat}{sat}

\DeclareMathOperator{\Real}{Re}
\DeclareMathOperator{\Imag}{Im}

\DeclareMathOperator{\Num}{num}
\DeclareMathOperator{\Den}{den}
\newcommand{\ueff}{u_{\rm eff}}
\newcommand{\uon}{u_{\rm on}}
\newcommand{\uoff}{u_{\rm off}}

\title{\LARGE \bf
Designing Bursting Types on the Nyquist Plot
}

\renewcommand{\authorrefmark}[1]{\raisebox{0pt}[0pt][0pt]{\textsuperscript{\footnotesize #1}}}

\author{Arthur Fyon\authorrefmark{1}, Julien Brandoit\authorrefmark{1}, Pierre Sacré\authorrefmark{1}, Guillaume Drion\authorrefmark{1}, \\Christian Fernandez Lorden\authorrefmark{1}, and Gustave Bainier\authorrefmark{1}
\thanks{This work was supported by the Belgian Government through the Federal Public Service Policy and Support (BOSA) grant NEMODEI. A.\ Fyon is a Postdoctoral Researcher of the Fonds de la Recherche Scientifique--FNRS. J. Brandoit is a FRIA Grantee of the Fonds de la Recherche Scientifique--FNRS. \authorrefmark{1}A.\ Fyon, J.\ Brandoit, P.\ Sacré, G.\ Drion, C.\ Fernandez Lorden, and G.\ Bainier are with the Department of Electrical Engineering and Computer Science, University of Liège, 4000 Liège, Belgium. \{afyon, jbrandoit, p.sacre, gdrion, christian.fernandezlorden, gustave.bainier\}@uliege.be.}
}
\begin{document}

\maketitle
\thispagestyle{empty}
\pagestyle{empty}

\begin{abstract}
A static nonlinearity in positive feedback around a linear frequency selector forms a spiking primitive, and one slow negative loop makes it a bursting primitive. We ask which types of bursting it produces, for any rational selector. Bursting requires that rest and spiking coexist in the spiking primitive, and we show that this coexistence is read where the Nyquist plot of the selector crosses the positive real axis. A zero DC gain, as in the high-pass primitive, excludes folds of equilibria, hence square-wave bursting. The largest crossing and its frequency decide how rest is lost. At a finite frequency, a criticality index computed from the selector decides whether the Hopf bifurcation is subcritical. When this crossing is only reached as the frequency goes to infinity, the spiking primitive behaves as a relay with hysteresis, and coexistence requires an impulse response that changes sign. These results give design rules, illustrated by three bursting primitives of minimal order two.
\end{abstract}

\section{Introduction}\label{sec:intro}

Neuromorphic control uses spikes as control signals~\cite{Sepulchre2022, Ribar2021}. A spike is a brief, all-or-none event, so the command is sparse and event-driven. This saves energy and matches event-based sensors and circuits~\cite{mendolia2026}. Integrate-and-fire units integrate their input and reset their state when it reaches a threshold. The spike is then an imposed jump, and the closed loop is a hybrid system, analyzed with hybrid systems tools~\cite{petri2025}. Excitable units have no reset: the spike is a transient of a continuous feedback system, as in neurons~\cite{Sepulchre2018}. Their firing pattern is then a property of the feedback, and tuning the feedback moves it from isolated spikes to bursts~\cite{Fyon2023}.

In animals, rhythms such as walking, swimming or breathing come from central pattern generators. These small neural circuits produce the rhythm without rhythmic input, and are made of bursting neurons~\cite{Fyon2026b}, which fire packets of spikes, called bursts, separated by silence. Such generators could also drive robots, and neuromorphic control could build them from bursting units. A burster has two timescales~\cite{Izhikevich2000, Franci2014, Fyon2024}. Its fast dynamics generate each spike. Its slow variable follows the activity and moves the fast dynamics between rest and spiking. The type of a burster is given by the two bifurcations of the fast dynamics, with the slow variable as parameter, that start and end the burst. Square-wave bursting starts at a fold of equilibria and ends at a homoclinic orbit. Elliptic bursting starts at a subcritical Hopf bifurcation and ends at a fold of cycles. Both need a range of the slow variable where rest and spiking coexist, which the slow variable sweeps back and forth. Parabolic bursting needs no coexistence, but a slow oscillation that drives the fast dynamics in and out of spiking~\cite{ErmentroutKopell1986, Ribar2017}: the burst is imposed from outside.

Bursting is thus attractive for control, but hard to design, since its type rests on nonlinear bifurcations. Mixed feedback gives a control reading of excitability: a fast positive loop triggers the spike, and slower negative loops end it~\cite{Sepulchre2019, Ribar2021}. Each loop still has its own nonlinearity, so excitable models remain hard to interpret and to design~\cite{Bainier2025}. A recent spiking primitive keeps a single nonlinearity, in positive feedback around a linear frequency selector, a first-order high-pass~\cite{Bainier2026_poster, bainier2block}. It can thus be analyzed with transfer functions~\cite{lorden2026, adriaens2026}. With the first-order high-pass, rest and spiking never coexist, and bursting needs a second, slower primitive to drive the first one. With a second-order band-pass, they coexist above a computable gain, and one slow loop gives elliptic bursting~\cite{Fyon2026ecc}. These two cases do not tell which property of the selector matters.

Classical control analyzes feedback loops in the frequency domain, for instance on the Nyquist plot, and harmonic balance extends this reading to nonlinear loops~\cite{Mees1979}. Neuromorphic control still lacks such tools. We show that the Nyquist plot of the selector predicts bursting, from three features: the DC gain of the selector, its largest crossing with the positive real axis for $\omega>0$, and the frequency of this crossing. The contributions are as follows.
\begin{itemize}
    \item A bursting primitive with one slow linear loop bursts only if rest and spiking coexist in its spiking primitive. With coexistence, an explicit condition on the input and on the slow gain gives bursting.
    \item A zero DC gain excludes folds of equilibria, hence square-wave bursting, for every selector.
    \item At a finite crossing frequency, a criticality index computed from the selector decides coexistence. When the crossing is only reached as the frequency goes to infinity, coexistence requires an impulse response that changes sign, read on the Nyquist plot near $\omega=0$.
\end{itemize}

Section~\ref{sec:setup} defines the spiking and bursting primitives, and the three Nyquist features. Section~\ref{sec:equilibria} shows that the DC gain decides whether a fold of equilibria can occur. Section~\ref{sec:onset} shows how rest is lost, and when rest and spiking coexist. Section~\ref{sec:burst} adds the slow loop. Section~\ref{sec:dictionary} gives design rules and three bursting primitives.

\textit{Notation.} The Laplace variable is $s$, and $w=H(s)\,y$ is the action of a filter $H$ on a signal $y$. Primes denote derivatives, with respect to $s$ for transfer functions. A subscript $e$ denotes an equilibrium value, and $\triangleq$ a definition.

\section{Spiking and bursting primitives}\label{sec:setup}

\subsection{The two primitives}

\begin{figure*}[t]
  \centering
  \input{figures/lcss_fig1.tex}
  \caption{(a) The bursting primitive: the spiking primitive~\eqref{eq:spiking} with the slow loop~\eqref{eq:sys}. (b) Nyquist plots ($\omega\geq0$, arrow: increasing $\omega$) of the selectors~\eqref{eq:examples}, with their Nyquist features; $Q=1$, $c=0.5$, $\tau_p=4$.}
  \label{fig:setup}
\end{figure*}
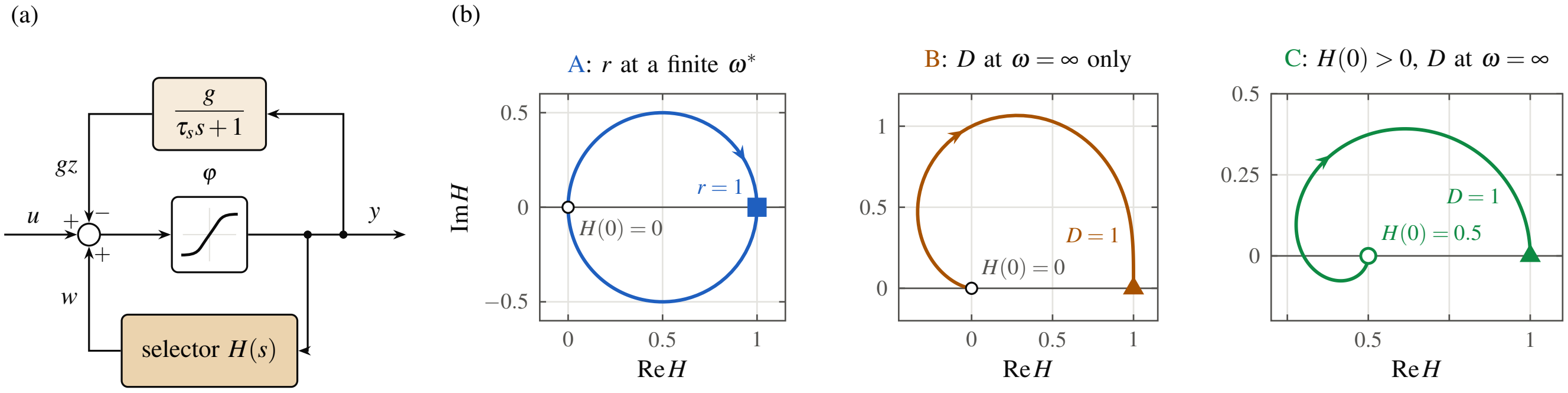

The spiking primitive closes a static nonlinearity $\varphi$ in positive feedback around a linear selector $H(s)$~\cite{bainier2block}:
\begin{equation}\label{eq:spiking}
y=\varphi(v),\qquad v=u+w,\qquad w=H(s)\,y .
\end{equation}
Here, $u$ is a constant input, $v$ and $y$ are the input and the output of $\varphi$, and $w$ is the output of the selector. In Bainier et al.~\cite{bainier2block}, $H$ is a first-order high-pass. It feeds back the fast changes of $y$, which trigger the spike, and blocks the constant ones, which brings the primitive back to rest. Thus $H(0)=0$. The bursting primitive adds a slow negative loop, which senses $y$ and enters at the input of $\varphi$, as in Fyon et al.~\cite{Fyon2026ecc} (Fig.~\ref{fig:setup}a):
\begin{equation}\label{eq:sys}
v=u-gz+w,\qquad \tau_s\dot z=-z+y ,
\end{equation}
with slow gain $g>0$ and a large time constant $\tau_s$. On the fast timescale, the bursting primitive thus reduces to the spiking primitive~\eqref{eq:spiking} with the effective input $\ueff\triangleq u-gz$.

\begin{assumptionx}[Blocks]\label{as:blocks}
\begin{enumerate}[label=(\roman*), leftmargin=*, nosep]
\item $H$ is rational, with a minimal realization $\dot x=Ax+By$, $w=Cx+Dy$, where $A$ is Hurwitz and $D=\lim_{s\to\infty}H(s)$. We write $H=\Num/\Den$, with $\Den$ monic of degree~$n$.
\item $\varphi$ is continuous and nondecreasing, with $0\leq\varphi'\leq k$ wherever it is differentiable. It is either three times differentiable, such as $\tanh(kv)$, or piecewise linear, such as the saturation $\sat_k(v)=\frac12(|kv+1|-|kv-1|)$. Also, $|H(0)|\,\varphi'(v)<1$ for $|v|$ large.
\end{enumerate}
\end{assumptionx}

If $D\neq0$, $y$ appears on both sides of $y=\varphi(\ueff+Cx+Dy)$. At fixed $x$, this algebraic loop can have several solutions $y$, which form branches as $x$ varies. Simulations regularize it with a fast lag $\varepsilon\dot y=-y+\varphi(v)$. Along a branch, this lag has the pole $-(1-\varphi'D)/\varepsilon$, so the branch is stable if and only if $\varphi'D<1$. The analysis uses the limit $\varepsilon\to0$.

\begin{assumptionx}[Ideal algebraic loop]\label{as:ideal}
The output $y$ stays on a stable branch, where $\varphi'D<1$, and jumps to another stable branch when its branch ends, at $\varphi'D=1$.
\end{assumptionx}

\subsection{Three Nyquist features}

As for any positive feedback loop, rest is lost where the Nyquist plot of $H$ meets the positive real axis~\cite{Mees1979}. The plot can meet this axis at $\omega=0$, with value $H(0)$, at finite frequencies $\omega>0$ where $H(j\omega)$ is real and positive, and in the limit $\omega\to\infty$, with value $D$, if $D>0$.

\begin{definition}[Nyquist features]\label{def:features}
The three Nyquist features of $H$ are (i)~the DC gain $H(0)$; (ii)~the dominant crossing $r$, the largest value at which the plot meets the positive real axis for $\omega>0$, with $D$ counted as the value at $\omega=\infty$; and (iii)~the crossing frequency $\omega^*$ at which $r$ is reached, with $\omega^*=\infty$ when $r=D$ is only reached in the limit. In that case, we write $H=D-G$, where $G$ is strictly proper with impulse response $\gamma(t)$, and we assume $\gamma_1\triangleq\gamma(0^+)=\lim_{s\to\infty}sG(s)>0$.
\end{definition}

Three selectors illustrate the cases (Fig.~\ref{fig:setup}b), with time scaled so that $\omega_n=1$ and $\tau=1$:
\begin{equation}\label{eq:examples}
\begin{gathered}
H_{\rm A}=\frac{s/Q}{s^2+s/Q+1},\qquad H_{\rm B}=\frac{s^2}{s^2+s/Q+1},\\
H_{\rm C}=\frac{\tau s}{\tau s+1}+\frac{c}{\tau_p s+1}.
\end{gathered}
\end{equation}
The band-pass $H_{\rm A}$ has $H_{\rm A}(0)=0$ and $r=1$ at $\omega^*=1$. The second-order high-pass $H_{\rm B}$ has $H_{\rm B}(0)=0$ and $\Imag H_{\rm B}(j\omega)>0$ for every $\omega>0$, so $r=D=1$ with $\omega^*=\infty$, and $G_{\rm B}=(s/Q+1)/(s^2+s/Q+1)$. The first-order high-pass with a slow positive lag $H_{\rm C}$, with $0<c<1$ and $\tau_p>\tau$, has $H_{\rm C}(0)=c$ and $D=1$, with $G_{\rm C}=1/(\tau s+1)-c/(\tau_p s+1)$. Since $1-\Real H_{\rm C}(j\omega)=1/(1+\tau^2\omega^2)-c/(1+\tau_p^2\omega^2)>0$, its finite crossings stay below $D$, so $r=D$ with $\omega^*=\infty$.

\section{Equilibria}\label{sec:equilibria}

At an equilibrium, all signals are constant, and the selector only passes its DC gain: $w_e=H(0)\,y_e$. With $y_e=\varphi(v_e)$, the input of $\varphi$ at rest solves
\begin{equation}\label{eq:F}
F(v_e)=\ueff,\qquad F(v)\triangleq v-H(0)\,\varphi(v).
\end{equation}
Near an equilibrium, $\varphi$ acts as a linear gain $\sigma\triangleq\varphi'(v_e)$, the \emph{loop gain}. A mode $e^{\lambda t}$ goes around the loop with gain $\sigma H(\lambda)$, and it is a free solution only if this gain is one. The eigenvalues are thus the zeros of $1-\sigma H(\lambda)$, that is, the roots of
\begin{equation}\label{eq:charpoly}
P(\lambda)\triangleq\Den(\lambda)-\sigma\Num(\lambda).
\end{equation}

\begin{proposition}[Equilibria]\label{prop:eq}
\begin{enumerate}[label=(\roman*), leftmargin=*, nosep]
\item If $kH(0)<1$, the equilibrium is unique for every $\ueff$.
\item If $H(0)=0$, no equilibrium on a stable branch has a zero eigenvalue, or an odd number of eigenvalues with positive real part. There is thus no fold of equilibria, no saddle-node on an invariant circle, and no homoclinic orbit to a saddle with one unstable direction.
\end{enumerate}
\end{proposition}

\begin{proof}
(i) $F'\geq1-kH(0)>0$, so $F$ increases from $-\infty$ to $+\infty$, and the level $\ueff$ meets its graph once. (ii) In general, $P(0)=\Den(0)\,(1-\sigma H(0))=\Den(0)\,F'(v_e)$, with $\Den(0)>0$ since $A$ is Hurwitz: a real eigenvalue crosses zero only where $F'=0$, at a fold of $F$. With $H(0)=0$, $P(0)=\Den(0)>0$. On a stable branch, the leading coefficient $1-\sigma D$ of $P$ is also positive. $P$ is thus positive at $\lambda=0$ and as $\lambda\to+\infty$: it has no zero root, and an even number of positive real roots. Complex roots come in conjugate pairs, so the number of unstable eigenvalues is even. A fold of equilibria and a saddle-node on an invariant circle need a zero eigenvalue, and a saddle with one unstable direction needs an odd number. Equilibria on an unstable branch are never visited (Assumption~\ref{as:ideal}).
\end{proof}

Fig.~\ref{fig:rules}c illustrates Proposition~\ref{prop:eq}(i).

Square-wave bursting starts at a fold of equilibria, so it is unavailable when $H(0)=0$. Conversely, if $H(0)\varphi'>1$ on an interval, $F$ decreases there and increases for $|v|$ large (Assumption~\ref{as:blocks}). Three equilibria exist for some $\ueff$, and rest can be lost at a fold of equilibria (Fig.~\ref{fig:rules}c), as with $H_{\rm C}$.

\section{Onset and coexistence}\label{sec:onset}

\subsection{How rest is lost}

Let $r_0\triangleq\max\{H(0),r\}$ be the largest crossing, $\omega=0$ included. As the loop gain $\sigma$ grows from zero, the eigenvalues start at the poles of $H$ and move continuously. One of them reaches the imaginary axis at $j\omega$ only if $1-\sigma H(j\omega)=0$, that is, only if the Nyquist plot crosses the positive real axis at $1/\sigma$. The first such $\sigma$ is $1/r_0$. The frequency of this first contact is the imaginary part of the eigenvalue that crosses, and it decides the bifurcation.

\begin{figure*}[t]
  \centering
  \input{figures/lcss_fig2.tex}
  \caption{(a) Peak-to-peak amplitude of $y$, fourth-order Butterworth band-pass with $\tanh$, $k$ on each side of $k_c=1.59$, swept from spiking (solid) and from rest (dashed). (b) Spike rate, saturation ($D=1$, $k=2$), with $G_{\rm B}$ and with the monotone $G$ of a first-order high-pass; inset: step responses of $G$. Shaded in (a) and (b): coexistence window. (c) $F$ of~\eqref{eq:F} for $H(s)=0.5/(s+1)$ and $\varphi=\tanh(kv)$, with $k=1$ and $k=4$. (d) Regimes of Proposition~\ref{prop:burst} for $H_{\rm B}$ ($Q=1$) with the saturation, $k=2$, $\tau_s=400$: $\uon=-0.5$, $\uoff=-0.643$, $\bar y(\uoff)=-0.734$, $g_{\min}=0.536$.}
  \label{fig:rules}
\end{figure*}
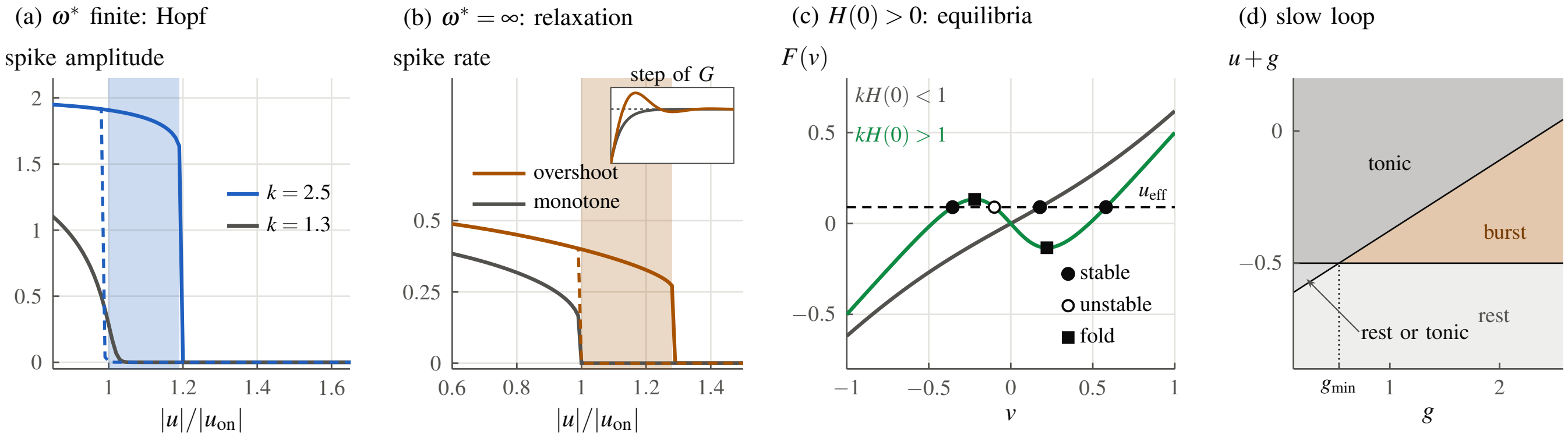

\begin{proposition}[Onset]\label{prop:onset}
Consider an equilibrium with loop gain $\sigma$.
\begin{enumerate}[label=(\roman*), leftmargin=*, nosep]
\item If $\sigma r_0<1$, it is exponentially stable.
\item As $\sigma$ increases through $1/r_0$, stability is lost through a fold of equilibria if $r_0=H(0)$, a Hopf bifurcation at frequency $\omega^*$ if $r_0=r$ with $\omega^*<\infty$, and a fold of the algebraic loop if $r_0=r=D$ with $\omega^*=\infty$.
\end{enumerate}
\end{proposition}

\begin{proof}
(i) For $\sigma<1/D$, the leading coefficient $1-\sigma D$ of $P$ is not zero, so the eigenvalues stay bounded, and the argument above applies. (ii) At $\sigma=1/r_0$, if $r_0=H(0)$, an eigenvalue reaches $0$, where $F'(v_e)=1-\sigma H(0)=0$: this is a fold of equilibria. If $r_0$ is reached at a finite $\omega^*$, a pair reaches $\pm j\omega^*$: this is a Hopf bifurcation. If $r_0=D$ with $\omega^*=\infty$, write $P=(1-\sigma D)\Den+\sigma\,\Den\,G$ from $H=D-G$, where $\Den\,G$ has degree $n-1$ and leading coefficient $\gamma_1$. As $\sigma\to1/D$, the leading coefficient of $P$ vanishes, and the next one tends to $\gamma_1/D>0$, so one eigenvalue behaves as $-\gamma_1/(D(1-\sigma D))$ and escapes to $-\infty$. Beyond $\sigma=1/D$, the equilibrium lies on an unstable branch, and $y$ jumps (Assumption~\ref{as:ideal}): this is a fold of the algebraic loop.
\end{proof}

We call \emph{onset} $\uon$ the input at which rest reaches $\sigma=1/r_0$. With a piecewise linear $\varphi$, $\sigma$ jumps at a corner, and rest is lost at the corner where the jump crosses $1/r_0$. At a finite $\omega^*$, spiking starts near $\omega^*$ with a continuous $y$: the spikes are \emph{smooth}. When $\omega^*=\infty$, $y$ jumps between the stable branches: these are \emph{relaxation} spikes.

When $\ueff$ increases past $\uon$, rest is lost and the primitive spikes. When $\ueff$ decreases again, spiking may persist below $\uon$, until it \emph{ends} at $\uoff$. On the interval $(\uoff,\uon)$, rest and spiking are both stable: they \emph{coexist}, and we call this interval the \emph{coexistence window}.

\subsection{Finite crossing frequency}

Near a Hopf bifurcation, rest and spiking coexist if and only if the bifurcation is subcritical. Let $\omega^*<\infty$ and $r>H(0)$, so that rest is lost at a Hopf bifurcation, and let $D=0$ and $H(2j\omega^*)\neq r$. Let $\varphi$ be smooth, with $\varphi'(v_e)=1/r$ at the onset, $\varphi_2\triangleq\varphi''(v_e)$ and $\varphi_3\triangleq\varphi'''(v_e)$. The slope of the Nyquist plot at the crossing is $a+jb\triangleq\frac{d}{d\omega}H(j\omega)$ at $\omega^*$. Since rest is stable below the onset, the plot crosses the real axis downward, and we assume $b<0$. $L(s)\triangleq H(s)/(1-H(s)/r)$ is the closed loop at the onset.

\begin{theorem}[Criticality, smooth nonlinearity]\label{thm:smooth}
Let
\begin{equation}\label{eq:kappa}
\chi\triangleq\frac{\varphi_3}{8}+\varphi_2^2\Big[\frac{L(0)}{4}+\frac{L(2j\omega^*)}{8}\Big],\qquad
\kappa\triangleq\Real\chi-\frac{a}{b}\Imag\chi .
\end{equation}
The Hopf bifurcation of Proposition~\ref{prop:onset} is subcritical if the criticality index $\kappa$ is positive, and supercritical if it is negative.
\end{theorem}

\begin{proof}
The bifurcation is subcritical if its first Lyapunov coefficient $\ell_1$ is positive, and $\ell_1$ follows from three objects~\cite[Ch.~3]{Kuznetsov2004}. First, the eigenvectors of the Jacobian $J=A+BC/r$ at $j\omega^*$. With $Cq=1$ and $\bar p^\top q=1$, they are $q=(j\omega^*I-A)^{-1}B/r$ and $\bar p^\top=\beta\,C(j\omega^*I-A)^{-1}/r$, with $\beta\triangleq\bar p^\top B=-r^2/H'(j\omega^*)$. Second, the quadratic and cubic terms in a state perturbation $\xi$, $B\varphi_2(C\xi)^2/2$ and $B\varphi_3(C\xi)^3/6$, which act only through $C\xi$. Third, the resolvents of $J$ at $0$ and $2j\omega^*$, seen from $B$ to $C$. By the Sherman--Morrison formula, $C(sI-J)^{-1}B=L(s)$. The three terms of $\ell_1$ thus become $\beta\varphi_3$, $2\beta\varphi_2^2L(0)$ and $\beta\varphi_2^2L(2j\omega^*)$, and $\ell_1$ has the sign of $\Real(\beta\chi)$. With $H'(j\omega^*)=b-ja$, $\Real(\beta\chi)=-r^2b\,\kappa/(a^2+b^2)$, which has the sign of $\kappa$ since $b<0$.
\end{proof}

Fig.~\ref{fig:rules}a illustrates Theorem~\ref{thm:smooth} on a fourth-order selector: spiking survives below the onset only above the critical gain $k_c$, where $\kappa$ changes sign.

The index $\kappa$ reads as a harmonic balance~\cite{Mees1979}. The cubic term $\varphi_3$ changes the gain seen by a small oscillation as its amplitude grows. The quadratic term $\varphi_2$ creates a constant and a second harmonic. They return through $L$ at $0$ and $2\omega^*$, and not through $H$, since the linear part of the loop already acts on them. The phase of $\chi$ shifts the frequency of the oscillation along the Nyquist plot, whose slope is $a/b$, and $\kappa$ is the change of gain that remains after this shift.

For $H_{\rm A}$, $\Real H_{\rm A}(j\omega)=|H_{\rm A}(j\omega)|^2$ peaks at $\omega^*$, so $a=0$, $L(0)=0$, and $L(2j)=-2j/(3Q)$ is imaginary. Hence $\kappa=\varphi_3/8$, and $\varphi_3=2k(2k-3)$ at the onset of $\tanh(kv)$: the bifurcation is subcritical if and only if $k>3/2$~\cite{Fyon2026ecc}.

\begin{remark}[Piecewise linear nonlinearity]\label{rem:pwl}
With a piecewise linear $\varphi$, $\varphi_3$ does not exist, and criticality is decided case by case, e.g., with Freire et al.~\cite[Theorem~5]{Freire1997}. For $H_{\rm A}$ with a corner at the onset, slope $k_{\rm out}<1$ on the side of rest and $k_{\rm in}>1$ beyond, both sides are foci if $Q>1/2$ and $k_{\rm in}-1<2Q$. A large orbit then spends half a turn on each side, and grows if the expansion on one side beats the contraction on the other, that is, if $k_{\rm in}+k_{\rm out}>2$: the bifurcation is subcritical.
\end{remark}

\subsection{Crossing reached as the frequency grows}

Let now $r=D>0$ with $\omega^*=\infty$, and take the saturation with $kD>1$. Write $\zeta\triangleq G(s)\,y$, so that $v=\ueff+Dy-\zeta$. The algebraic loop $y=\sat_k(\ueff+Dy-\zeta)$ has two stable branches, $y=+1$ for $\zeta\leq\theta_+$ and $y=-1$ for $\zeta\geq\theta_-$, with the \emph{jump thresholds}
\begin{equation}\label{eq:relay}
\theta_\pm\triangleq\ueff\pm h,\qquad h\triangleq D-1/k>0 .
\end{equation}
Its middle branch has $\varphi'D=kD>1$ and is unstable. By Assumption~\ref{as:ideal}, the spiking primitive is thus a relay with hysteresis around $G$: $y$ only takes the values $\pm1$, and switches to $-1$ when $\zeta$ rises above $\theta_+$, and to $+1$ when $\zeta$ falls below $\theta_-$. Rest on $y=-1$ is $\zeta_e=-G(0)$, and exists if and only if $\ueff\leq\uon=h-G(0)$. To leave rest on $y=-1$, $\zeta$ must fall below $\theta_-$, that is, below its own value at rest. When $\gamma\geq0$, $\zeta$ is a positive average of past outputs, and never goes below its value when $y$ stays at $-1$. Coexistence thus requires an impulse response $\gamma$ that changes sign.

\begin{figure*}[t]
  \centering
  \input{figures/lcss_fig3.tex}
  \caption{The three bursting primitives of Table~\ref{tab:dict}. (a) A: $Q=1$, $\omega_n=2\pi$ ($f_c=1$\,Hz), $k=3$, $\tau_s=20$, $g=0.55$, $u=-0.78$. (b) B: $Q=1$, $k=2$, $\tau_s=100$, $g=1.5$, $u=-1.85$. (c) C: $c=0.5$, $\tau_p=4$, piecewise linear $\varphi$ with corners at $v=0$, $0.5$, $2.5$ and slopes $0.2$, $4$, $1.2$, $0.2$, $\tau_s=200$, $g=0.5$, $u=0.05$. Top: rest and spiking against $\ueff$, with the burst trajectory. Middle: output. Bottom: normalized rate and amplitude per interspike interval.}
  \label{fig:bursters}
\end{figure*}
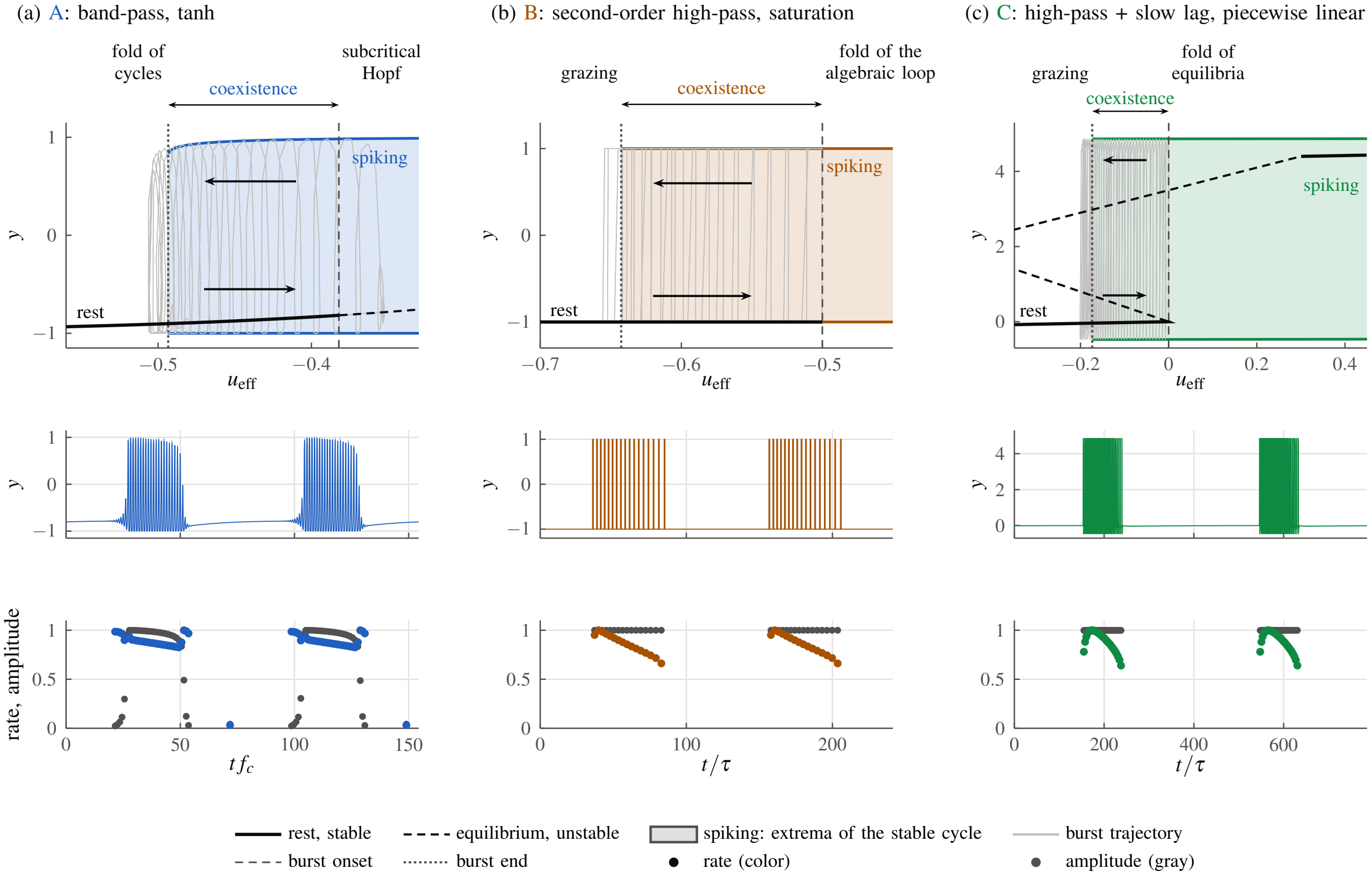

\begin{theorem}[No coexistence without sign change]\label{thm:monotone}
No periodic orbit coexists with stable rest in two cases: (i)~$\varphi$ is the saturation and $\gamma(t)\geq0$ for all $t\geq0$; (ii)~$G$ has order one, for any $\varphi$.
\end{theorem}

\begin{proof}
(i) With the saturation, $y$ only takes the values $\pm1$. Let $\ueff<\uon$, so that $\theta_-<-G(0)$, and consider a periodic orbit. Since $\gamma\geq0$ and $y\geq-1$,
\[
\zeta(t)=\int_0^\infty\gamma(t')\,y(t-t')\,dt'\ \geq\ -\int_0^\infty\gamma(t')\,dt'=-G(0)>\theta_- .
\]
The orbit can never switch to $+1$. It stays on one branch, where $y$ is constant and $\zeta$ converges to an equilibrium. Rest on $y=+1$ is symmetric. (ii) If $G=\gamma_1/(s+\alpha)$, $\zeta$ is a scalar state. On a stable branch, $\dot\zeta=-\alpha\zeta+\gamma_1y(\zeta)$, whose right-hand side decreases in $\zeta$ since $dy/d\zeta=-\varphi'/(1-\varphi'D)\leq0$. This scalar flow cannot oscillate, so a periodic orbit must jump between two branches. But on the branch of rest, every trajectory converges to rest and never reaches its end.
\end{proof}

\begin{proposition}[Overshoot]\label{prop:overshoot}
If $G(0)>0$ and $H'(0)\leq0$, the step response of $G$ exceeds $G(0)$, and $\gamma$ changes sign.
\end{proposition}

\begin{proof}
Let $\Gamma(t)\triangleq\int_0^t\gamma$ be the step response of $G$. The Laplace transform of $G(0)-\Gamma$ is $(G(0)-G(s))/s=(H(s)-H(0))/s$, so $\int_0^\infty(G(0)-\Gamma(t))\,dt=H'(0)\leq0$. Since $G(0)-\Gamma(0)=G(0)>0$, $\Gamma$ exceeds $G(0)$ somewhere. A nonnegative $\gamma$ would give a nondecreasing $\Gamma$, never above $G(0)$.
\end{proof}

Fig.~\ref{fig:rules}b illustrates Theorem~\ref{thm:monotone} and Proposition~\ref{prop:overshoot}: the first-order high-pass gives a $G$ of order one and no coexistence, and $G_{\rm B}$, which overshoots, gives coexistence.

Since $H(j\omega)\approx H(0)+j\omega H'(0)$, $H'(0)\leq0$ means that the Nyquist plot leaves $H(0)$ downward or along the real axis, as in Fig.~\ref{fig:setup}b for $H_{\rm B}$, with $H_{\rm B}'(0)=0$, and for $H_{\rm C}$, with $H_{\rm C}'(0)=\tau-c\tau_p<0$.

\begin{conjecture}[Overshoot gives coexistence]\label{conj:overshoot}
With the saturation, if the step response of $G$ exceeds $G(0)$, rest and spiking coexist on an interval $(\uon-\eta,\uon)$, $\eta>0$.
\end{conjecture}

\section{Bursting with one slow loop}\label{sec:burst}

With $\ueff=u-gz$, the slow equation of~\eqref{eq:sys} reads
\begin{equation}\label{eq:slow}
\tau_s\dot u_{\rm eff}=u-\ueff-g\,y .
\end{equation}
Let $y_{\rm rest}(\ueff)$ be the output at rest, and $\bar y(\ueff)$ the mean output over one spiking period.

\begin{proposition}[Bursting]\label{prop:burst}
Assume that (H1) rest is exponentially stable for $\ueff<\uon$, and spiking for $\ueff>\uoff$; (H2) at $\uon$ and $\uoff$, the spiking primitive jumps to the other attractor; (H3) $y_{\rm rest}$ and $\bar y$ are continuous and nondecreasing. Consider the reduced slow flow, which is~\eqref{eq:slow} with $y$ replaced by $y_{\rm rest}(\ueff)$ on rest and by $\bar y(\ueff)$ on spiking. It has a bursting cycle, along which $\ueff$ oscillates between $\uoff$ and $\uon$, if and only if
\begin{equation}\label{eq:burst}
g\,\big[\bar y(\uoff)-y_{\rm rest}(\uon)\big]>\uon-\uoff
\end{equation}
and $u\in\big(\uon+g\,y_{\rm rest}(\uon),\ \uoff+g\,\bar y(\uoff)\big)$. If rest and spiking never coexist, it has a unique, globally attracting fixed point.
\end{proposition}

\begin{proof}
On rest, the right-hand side $u-\ueff-g\,y_{\rm rest}(\ueff)$ decreases in $\ueff$ by (H3), so $\ueff$ reaches $\uon$ if and only if $u>\uon+g\,y_{\rm rest}(\uon)$. On spiking, $\ueff$ likewise reaches $\uoff$ if and only if $u<\uoff+g\,\bar y(\uoff)$. Both hold for some $u$ if and only if~\eqref{eq:burst} holds, and (H2) closes the cycle. Without coexistence, the mean output is a single-valued nondecreasing function of $\ueff$, and the scalar flow has a unique, globally attracting fixed point~\cite[Proposition~7]{Fyon2026ecc}.
\end{proof}

Fig.~\ref{fig:rules}d illustrates Proposition~\ref{prop:burst}. For $H_{\rm B}$ with the saturation, $y_{\rm rest}=-1$, so the bursting region is a wedge in the plane $(g,u+g)$, between the line $u+g=\uon$ and a line of slope $1+\bar y(\uoff)$. Bursting then requires $g>g_{\min}\triangleq(\uon-\uoff)/(1+\bar y(\uoff))$. Below the wedge, the primitive rests; above it, it spikes without bursts, \emph{tonically}; for $g<g_{\min}$, rest and spiking are both stable. The wedge is thin, and mapping such regions is active research~\cite{adriaens2026, Brandoit2026}.

For $\tau_s$ large, the bursting primitive follows the reduced slow flow, by geometric singular perturbation theory on rest~\cite{Fenichel1979} and averaging on spiking~\cite{Pontryagin1960} (Fig.~\ref{fig:bursters}).

\section{Design rules}\label{sec:dictionary}

\begin{table}[t]
  \caption{Design rules and three bursting primitives}
  \label{tab:dict}
  \centering
  \footnotesize
  \setlength{\tabcolsep}{3pt}
  \begin{tabular}{@{}llll@{}}
    \toprule
     & A & B & C \\
    \midrule
    selector & $H_{\rm A}$ & $H_{\rm B}$ & $H_{\rm C}$ \\
    nonlinearity & $\tanh$ & saturation & piecewise linear \\
    DC gain & $0$ & $0$ & $kH(0)>1$ \\
    $\omega^*$ & finite & $\infty$ & $\infty$ \\
    coexistence & $\kappa>0$ & overshoot of $G$ & overshoot of $G$ \\
    onset & subcritical Hopf & fold of the & fold of equilibria \\
     & & algebraic loop & \\
    end & fold of cycles & grazing & grazing \\
    spikes & smooth & relaxation & relaxation \\
    modulated & amplitude & rate & rate \\
    \bottomrule
  \end{tabular}
\end{table}

The results give a design procedure in four steps, summarized in Table~\ref{tab:dict}.
\begin{enumerate}[label=\arabic*), leftmargin=*, nosep]
\item \emph{DC gain.} $H(0)=0$ excludes every fold of equilibria, and $kH(0)>1$ creates one.
\item \emph{Crossing frequency.} A finite $\omega^*$ gives a Hopf onset and smooth spikes. $\omega^*=\infty$ gives a fold of the algebraic loop and relaxation spikes.
\item \emph{Coexistence.} At a finite $\omega^*$, choose $\varphi$ so that $\kappa>0$. At $\omega^*=\infty$, choose $H$ with $H'(0)\leq0$, so that $G$ overshoots.
\item \emph{Slow loop.} Place $g$ and $u$ by Proposition~\ref{prop:burst}.
\end{enumerate}
Every bursting primitive needs $n\geq2$. With $D=0$ and $n=1$, the spiking primitive is scalar and has no periodic orbit. With $D>0$ and $n=1$, $G$ has order one, and Theorem~\ref{thm:monotone} excludes coexistence for every nonlinearity. The primitives of Fig.~\ref{fig:bursters} reach this bound, and A is the elliptic burster of Fyon et al.~\cite{Fyon2026ecc}. In primitive~B, spiking ends when the minimum of $\zeta$ along the cycle \emph{grazes} $\theta_-$, that is, touches it without crossing it~\cite{diBernardo2008}. In primitive~C, $kH(0)>1$, and the slope of $\varphi$ jumps across both $1/D$ and $1/H(0)$ at the corner that bounds rest, so rest meets a second equilibrium there and is lost at a fold of equilibria. $G_{\rm C}$ overshoots, and spiking survives below the onset, although Theorem~\ref{thm:monotone} does not cover this nonlinearity. Spiking ends again by grazing. Once regularized, grazing becomes a fold of cycles, and C a fold/fold-cycle burster~\cite{Izhikevich2000}.

\section{Conclusion}\label{sec:conclusion}

Three Nyquist features of the selector tell which types of bursting a primitive can produce. The DC gain decides whether a fold of equilibria, hence square-wave bursting, is possible. The dominant crossing and its frequency decide how rest is lost and whether rest and spiking can coexist, through the criticality index at a finite frequency, and through the sign of the impulse response of $G$ otherwise.

The necessary conditions hold for every rational selector, and the resulting rules suffice for the three primitives of Table~\ref{tab:dict}. The main open question is square-wave bursting, which ends at a homoclinic orbit, a global event that the Nyquist features do not capture. Conjecture~\ref{conj:overshoot} also remains open. Since each rule acts on one feature of the selector, a primitive moves between types of bursting by tuning a single block, much as neuromodulation does in biology~\cite{Fyon2023, Fyon2026a}. A CMOS realization of the selectors~\cite{mendolia2026} would make this a hardware design procedure.


\section*{Acknowledgment}

The authors used Claude (Anthropic) to help edit the text, and checked all content. The code is available at \url{https://github.com/arthur-fyon/CDC_2027_Fyon}.

\addtolength{\textheight}{-0cm}   

\bibliographystyle{ieeetr}
\bibliography{refs}

\end{document}

%% file: figures/lcss_style.tex
\usepackage{pgfplots}
\pgfplotsset{compat=1.18}
\usepgfplotslibrary{groupplots,fillbetween}
\usetikzlibrary{arrows.meta,calc,positioning,decorations.markings}

\providecommand{\lcssdata}{figures/data}

\definecolor{cInk}{HTML}{0B0B0B}
\definecolor{cMuted}{HTML}{52514E}
\definecolor{cGrid}{HTML}{E4E3DF}
\definecolor{cBlue}{HTML}{1F5FBF}      
\definecolor{cRed}{HTML}{D62728}       
\definecolor{cGreen}{HTML}{0E8A43}     
\definecolor{cLightGreen}{HTML}{7DB52A}
\definecolor{cBrown}{HTML}{8C5A2B}
\definecolor{cPurple}{HTML}{7B3FBF}
\definecolor{cOrange}{HTML}{E07B00}
\definecolor{cDarkOrange}{HTML}{A85200}
\definecolor{cSand}{HTML}{EBD3AE}      
\definecolor{cSandLight}{HTML}{F5E6CC}
\definecolor{cPaper}{HTML}{FBF7EE}
\colorlet{cTraj}{cMuted!35!white}      
\colorlet{cA}{cBlue}
\colorlet{cB}{cDarkOrange}
\colorlet{cC}{cGreen}

\newlength{\lcssonecol}
\newlength{\lcsstwocol}

\pgfplotsset{
  table/col sep=comma,
  lcss/.style={
    scale only axis, axis lines*=left, unbounded coords=jump,
    axis line style={cMuted, line width=0.5pt}, tick style={cMuted, line width=0.5pt}, major tick length=2pt,
    tick label style={font=\scriptsize, color=cMuted}, label style={font=\footnotesize, color=cInk},
    title style={font=\footnotesize, color=cInk, yshift=-0.8ex},
    xlabel style={yshift=0.6ex}, ylabel style={yshift=-0.4ex},
    grid=major, major grid style={cGrid, line width=0.5pt},
    every axis plot/.append style={line width=0.9pt, mark size=1.3pt},
    legend style={draw=none, fill=none, font=\scriptsize, /tikz/every even column/.append style={column sep=7pt}},
    legend cell align=left,
    scaled ticks=false, /pgf/number format/fixed, /pgf/number format/1000 sep={},
  },
  lcss box/.style={lcss, axis lines*=box},
  stable/.style={solid, line width=0.9pt},
  unstable/.style={densely dashed, line width=0.8pt},
  trajectory/.style={cTraj, solid, line width=0.3pt, forget plot},
  onset line/.style={cMuted, densely dashed, line width=0.6pt, forget plot},
  end line/.style={cMuted, densely dotted, line width=0.8pt, forget plot},
  level/.style={cMuted, densely dotted, line width=0.6pt, forget plot},
  shade/.style={fill=#1, fill opacity=0.15, draw=none, forget plot},
  shade/.default=cRed,
}

\tikzset{
  wire/.style={cInk, line width=0.6pt},
  arr/.style={wire, -{Stealth[length=4pt, width=3pt]}},
  blk/.style={draw=cInk, line width=0.6pt, rounded corners=2pt, align=center, inner sep=3pt,
              font=\footnotesize, minimum height=2.3em},
  bif label/.style={font=\scriptsize, cInk, align=center, inner sep=1pt},
  region label/.style={font=\scriptsize, align=center, inner sep=1pt},
  flow/.style={line width=0.8pt, -{Stealth[length=4pt, width=3pt]}},
  sumnode/.style={draw=cInk, line width=0.6pt, circle, fill=white, inner sep=0pt, minimum size=7pt},
  tap/.style={circle, fill=cInk, inner sep=0pt, minimum size=2.6pt},
  annot/.style={cMuted, line width=0.4pt, -{Stealth[length=3pt, width=2.2pt]}},
  nl/.style={blk, fill=white, minimum width=2.4em, minimum height=2.4em,
    path picture={
      \draw[cGrid, line width=0.4pt] ([xshift=-0.85em]path picture bounding box.center) -- ++(1.7em,0);
      \draw[cGrid, line width=0.4pt] ([yshift=-0.85em]path picture bounding box.center) -- ++(0,1.7em);
      \draw[cInk, line width=0.9pt] ([shift={(-0.9em,-0.65em)}]path picture bounding box.center)
        .. controls +(0.55em,0) and +(-0.35em,-0.5em) .. ([shift={(0em,0em)}]path picture bounding box.center)
        .. controls +(0.35em,0.5em) and +(-0.55em,0) .. ([shift={(0.9em,0.65em)}]path picture bounding box.center);
    }},
}

%% file: figures/lcss_fig1.tex
%
%

\begin{minipage}[b]{0.27\textwidth}
\centering
\begin{tikzpicture}[x=1cm, y=1cm]
  \node[sumnode] (sum) at (0,0) {};
  \node[nl] (phi) at (1.35,0) {};
  \node[font=\scriptsize, anchor=south] at (phi.north) {$\varphi$};
  \node[blk, fill=cSand, minimum width=5.6em] (H) at (1.35,-1.3) {selector $H(s)$};
  \node[blk, fill=cSand!45, minimum width=3.6em] (slow) at (1.35,1.35) {$\dfrac{g}{\tau_s s+1}$};
  \coordinate (tapH) at (2.45,0);
  \coordinate (tapS) at (2.85,0);
  \draw[arr] (-0.95,0) -- node[above, font=\footnotesize, pos=0.4] {$u$} (sum.west);
  \draw[arr] (sum.east) -- (phi.west);
  \draw[wire] (phi.east) -- (tapS);
  \draw[arr] (tapS) -- node[above, font=\footnotesize] {$y$} (3.55,0);
  \node[tap] at (tapH) {}; \node[tap] at (tapS) {};
  \draw[arr] (tapH) |- (H.east);
  \draw[arr] (H.west) -| node[left, font=\footnotesize, pos=0.75] {$w$} (sum.south);
  \draw[arr] (tapS) |- (slow.east);
  \draw[arr] (slow.west) -| node[left, font=\footnotesize, pos=0.75] {$g z$} (sum.north);
  \node[font=\scriptsize] at ([shift={(-0.2,0.15)}]sum.center) {$+$};
  \node[font=\scriptsize] at ([shift={(0.15,-0.22)}]sum.center) {$+$};
  \node[font=\scriptsize] at ([shift={(0.15,0.24)}]sum.center) {$-$};
  \node[font=\footnotesize, anchor=south west] at (-1.0,2.2) {(a)};
\end{tikzpicture}
\end{minipage}%
\hfill
\begin{minipage}[b]{0.71\textwidth}
\centering
\pgfplotsset{nyq/.style={lcss, axis lines*=box, height=1.0in, width=2.2in, axis equal image,
    clip=false, title style={yshift=0.2ex}, xlabel={$\mathrm{Re}\,H$}},
  realaxis/.style={cMuted, line width=0.5pt, forget plot},
  locus/.style={line width=1.1pt, postaction={decorate}, decoration={markings,
    mark=at position 0.42 with {\arrow{Stealth[length=5pt, width=4pt]}}}}}
\begin{tikzpicture}
\begin{groupplot}[nyq, group style={group size=3 by 1, horizontal sep=0.5in}]
\nextgroupplot[xmin=-0.15, xmax=1.15, ymin=-0.6, ymax=0.6, xtick={0,0.5,1}, ytick={-0.5,0,0.5},
    ylabel={$\mathrm{Im}\,H$}, title={\textcolor{cA}{A}: $r$ at a finite $\omega^*$}]
  \addplot[realaxis] coordinates {(-0.15,0) (1.15,0)};
  \addplot[cA, locus] table[x=re, y=im] {\lcssdata/fig1b_bp2_pos.csv};
  \addplot[cInk, only marks, mark=*, mark size=1.8pt, mark options={fill=white, line width=0.6pt}] coordinates {(0,0)};
  \addplot[cA, only marks, mark=square*, mark size=2.6pt] coordinates {(1,0)};
  \node[region label, cA, anchor=south east] at (axis cs:0.95,0.05) {$r=1$};
  \node[region label, cMuted, anchor=north west] at (axis cs:0.04,-0.04) {$H(0)=0$};

\nextgroupplot[xmin=-0.45, xmax=1.15, ymin=-0.2, ymax=1.2, xtick={0,0.5,1}, ytick={0,0.5,1},
    title={\textcolor{cB}{B}: $D$ at $\omega=\infty$ only}]
  \addplot[realaxis] coordinates {(-0.45,0) (1.15,0)};
  \addplot[cB, locus] table[x=re, y=im] {\lcssdata/fig1b_hp2_pos.csv};
  \addplot[cInk, only marks, mark=*, mark size=1.8pt, mark options={fill=white, line width=0.6pt}] coordinates {(0,0)};
  \addplot[cB, only marks, mark=triangle*, mark size=3pt] coordinates {(1,0)};
  \node[region label, cB, anchor=south east] at (axis cs:0.94,0.26) {$D=1$};
  \node[region label, cMuted, anchor=south west] at (axis cs:0.04,0.03) {$H(0)=0$};

\nextgroupplot[xmin=0.2, xmax=1.1, ymin=-0.2, ymax=0.5, xtick={0.25,0.5,0.75,1}, xticklabels={,0.5,,1},
    ytick={0,0.25,0.5}, title={\textcolor{cC}{C}: $H(0)>0$, $D$ at $\omega=\infty$}]
  \addplot[realaxis] coordinates {(0.2,0) (1.1,0)};
  \addplot[cC, locus] table[x=re, y=im] {\lcssdata/fig1b_routec_pos.csv};
  \addplot[cC, only marks, mark=*, mark size=2.4pt, mark options={fill=white, line width=0.9pt}] coordinates {(0.5,0)};
  \addplot[cC, only marks, mark=triangle*, mark size=3pt] coordinates {(1,0)};
  \node[region label, cC, anchor=south west] at (axis cs:0.53,0.02) {$H(0)=0.5$};
  \node[region label, cC, anchor=south east] at (axis cs:0.92,0.15) {$D=1$};
\end{groupplot}
\node[font=\footnotesize, anchor=south west] at ([yshift=2pt]group c1r1.outer north west) {(b)};
\end{tikzpicture}
\end{minipage}

%% file: figures/lcss_fig2.tex
%
%

\input{\lcssdata/fig2_marks.tex}
\input{\lcssdata/fig2c_marks.tex}
\begin{tikzpicture}
\begin{axis}[lcss, name=pa, width=96pt, height=1.3in,
    xmin=0.85, xmax=1.65, ymin=-0.05, ymax=2.15,
    xlabel={$|u|/|u_{\rm on}|$},
    legend style={at={(0.99,0.68)}, anchor=north east}, legend image post style={xscale=0.6}]
  \fill[cA, fill opacity=0.22] (axis cs:1,-0.05) rectangle (axis cs:\lcssFfoldsub,2.15);
  \addplot[cA, line width=1.2pt] table[x=x, y=down] {\lcssdata/fig2a_sub.csv};
  \addlegendentry{$k=2.5$}
  \addplot[cMuted, line width=1.2pt] table[x=x, y=down] {\lcssdata/fig2a_sup.csv};
  \addlegendentry{$k=1.3$}
  \addplot[cA, densely dashed, line width=1pt, forget plot] table[x=x, y=up] {\lcssdata/fig2a_sub.csv};
\end{axis}
\node[font=\footnotesize, anchor=south west] at ([yshift=12pt]pa.outer north west) {(a) $\omega^*$ finite: Hopf};
\node[font=\footnotesize, color=cInk, anchor=south west, inner sep=0pt] at ([yshift=2pt]pa.outer north west) {spike amplitude};

\begin{axis}[lcss, name=pb, at={($(pa.south east)+(32.98pt,0)$)}, anchor=south west,
    width=94pt, height=1.3in,
    xmin=0.6, xmax=1.5, ymin=-0.02, ymax=1.0, ytick={0,0.25,0.5},
    xlabel={$|u|/|u_{\rm on}|$},
    legend style={at={(0.03,0.75)}, anchor=north west}]
  \fill[cB, fill opacity=0.22] (axis cs:1,-0.02) rectangle (axis cs:\lcssFfoldos,1.0);
  \addplot[cB, line width=1.2pt] table[x=x, y=down] {\lcssdata/fig2b_os.csv};
  \addlegendentry{overshoot}
  \addplot[cMuted, line width=1.2pt] table[x=x, y=down] {\lcssdata/fig2b_mono.csv};
  \addlegendentry{monotone}
  \addplot[cB, densely dashed, line width=1pt, forget plot] table[x=x, y=up] {\lcssdata/fig2b_os.csv};
  
\end{axis}
\begin{axis}[lcss, name=pbi, at={($(pb.north east)+(-3pt,-3pt)$)}, anchor=north east,
    width=0.55in, height=0.34in, grid=none, xmin=0, xmax=12, ymin=0, ymax=1.4,
    xtick=\empty, ytick=\empty, axis lines*=box, axis line style={cMuted, line width=0.4pt},
    title={step of $G$}, title style={font=\scriptsize, yshift=-1.2ex},
    axis background/.style={fill=white}]
  \addplot[cMuted, densely dotted, line width=0.5pt] coordinates {(0,1) (12,1)};
  \addplot[cMuted, line width=0.9pt] table[x=t, y=step] {\lcssdata/fig2b_step_mono.csv};
  \addplot[cB, line width=0.9pt] table[x=t, y=step] {\lcssdata/fig2b_step_os.csv};
\end{axis}
\node[font=\footnotesize, anchor=south west] at ([yshift=12pt]pb.outer north west) {(b) $\omega^*=\infty$: relaxation};
\node[font=\footnotesize, color=cInk, anchor=south west, inner sep=0pt] at ([yshift=2pt]pb.outer north west) {spike rate};

\begin{axis}[lcss, name=pf, at={($(pb.south east)+(33.49pt,0)$)}, anchor=south west,
    width=106pt, height=1.3in,
    xmin=-1, xmax=1, ymin=-0.8, ymax=0.8, xtick={-1,-0.5,0,0.5,1}, ytick={-0.5,0,0.5},
    xlabel={$v$}, samples=161, domain=-1:1,
    legend style={at={(0.98,0.03)}, anchor=south east}]
  \addplot[cMuted, line width=1.2pt, forget plot] {x-0.5*tanh(x)};
  \addplot[cC, line width=1.2pt, forget plot] {x-0.5*tanh(4*x)};
  \node[region label, cMuted, anchor=north west] at (axis cs:-0.97,0.78) {$kH(0)<1$};
  \node[region label, cC, anchor=north west] at (axis cs:-0.97,0.56) {$kH(0)>1$};
  \addplot[cInk, densely dashed, line width=0.7pt, domain=-1:1, samples=2, forget plot] {0.09};
  \node[region label, cInk, anchor=south east] at (axis cs:0.98,0.11) {$u_{\rm eff}$};
  \addplot[cInk, only marks, mark=*, mark size=1.8pt] coordinates {(-0.3547,0.09) (0.5805,0.09) (0.1781,0.09)};
  \addlegendentry{stable}
  \addplot[cInk, only marks, mark=*, mark size=1.8pt, mark options={fill=white, line width=0.7pt}] coordinates {(-0.1,0.09)};
  \addlegendentry{unstable}
  \addplot[cInk, only marks, mark=square*, mark size=1.6pt] coordinates {(-0.2203,0.1332) (0.2203,-0.1332)};
  \addlegendentry{fold}
\end{axis}
\node[font=\footnotesize, anchor=south west] at ([yshift=12pt]pf.outer north west) {(c) $H(0)>0$: equilibria};
\node[font=\footnotesize, color=cInk, anchor=south west, inner sep=0pt] at ([yshift=2pt]pf.outer north west) {$F(v)$};

\begin{axis}[lcss, name=pc, at={($(pf.south east)+(38.32pt,0)$)}, anchor=south west,
    width=87.16pt, height=1.3in, grid=none, axis on top,
    xmin=0.12, xmax=2.58, ymin=-0.9, ymax=0.2,
    xlabel={$g$}, xtick={1,2},
    extra x ticks={\lcssWgmin}, extra x tick labels={$g_{\min}$},
    extra x tick style={tick label style={color=cInk}}]
  \fill[cMuted!10] (axis cs:0.12,-0.9) -- (axis cs:2.58,-0.9) -- (axis cs:2.58,\lcssWxon)
       -- (axis cs:\lcssWgmin,\lcssWxon) -- (axis cs:0.12,\lcssWhiL) -- cycle;
  \fill[cMuted!32] (axis cs:0.12,\lcssWxon) -- (axis cs:\lcssWgmin,\lcssWxon) -- (axis cs:2.58,\lcssWhiR)
       -- (axis cs:2.58,0.2) -- (axis cs:0.12,0.2) -- cycle;
  \fill[cB!32] (axis cs:\lcssWgmin,\lcssWxon) -- (axis cs:2.58,\lcssWxon) -- (axis cs:2.58,\lcssWhiR) -- cycle;
  \fill[cMuted!20] (axis cs:0.12,\lcssWhiL) -- (axis cs:\lcssWgmin,\lcssWxon)
       -- (axis cs:0.12,\lcssWxon) -- cycle;
  \draw[cInk, line width=0.5pt] (axis cs:0.12,\lcssWxon) -- (axis cs:2.58,\lcssWxon);
  \draw[cInk, line width=0.5pt] (axis cs:0.12,\lcssWhiL) -- (axis cs:2.58,\lcssWhiR);
  \draw[cInk, densely dotted, line width=0.5pt] (axis cs:\lcssWgmin,-0.9) -- (axis cs:\lcssWgmin,\lcssWxon);
  \node[region label, cMuted] at (axis cs:1.95,-0.7) {rest};
  \node[region label, cInk] at (axis cs:1.0,-0.12) {tonic};
  \node[region label, cB!70!black] at (axis cs:2.05,-0.38) {burst};
  \draw[annot] (axis cs:0.72,-0.76) node[anchor=west, region label, cInk, inner sep=0.5pt] {rest or tonic} -- (axis cs:0.24,-0.56);
\end{axis}
\node[font=\footnotesize, anchor=south west] at ([yshift=12pt]pc.outer north west) {(d) slow loop};
\node[font=\footnotesize, color=cInk, anchor=south west, inner sep=0pt] at ([yshift=2pt]pc.outer north west) {$u+g$};
\end{tikzpicture}

%% file: figures/lcss_fig3.tex
%
%

\input{\lcssdata/fig3_marks.tex}
\pgfplotsset{
  lcss diagram/.style={lcss, height=1.15in, clip mode=individual, grid=none,
    title style={at={(0,1)}, anchor=south west, xshift=-0.3in, yshift=34pt},
    xlabel={$u_{\rm eff}$}, ylabel={$y$}},
  lcss trace/.style={lcss, height=0.55in, xmin=0, xticklabels={}, ylabel={$y$}},
  lcss isi/.style={lcss, height=0.55in, xmin=0, ymin=0, ymax=1.1, ytick={0,0.5,1}},
}
\def\lcssbist#1#2#3#4#5{%
  \draw[cInk, line width=0.5pt, {Stealth[length=3pt]}-{Stealth[length=3pt]}] (axis cs:#1,#3) -- (axis cs:#2,#3);
  \node[region label, #5, anchor=south] at (axis cs:{0.5*(#1)+0.5*(#2)},#4) {coexistence};}
\begin{tikzpicture}
\begin{groupplot}[lcss,
    group style={group size=3 by 3, horizontal sep=0.62in, vertical sep=0.42in},
    width=1.8in]

\nextgroupplot[lcss diagram, xmin=-0.56, xmax=-0.33, ymin=-1.15, ymax=1.15,
               title={(a) \textcolor{cA}{A}: band-pass, $\tanh$}]
  \addplot[name path=Amax, cA, line width=1pt] table[x=ueff, y=ymax] {\lcssdata/fig3_A_cyc_stable.csv};
  \addplot[name path=Amin, cA, line width=1pt] table[x=ueff, y=ymin] {\lcssdata/fig3_A_cyc_stable.csv};
  \addplot[cA, fill opacity=0.15, draw=none, forget plot] fill between[of=Amax and Amin];
  \addplot[trajectory] table[x=ueff, y=y] {\lcssdata/fig3_A_traj.csv};
  \addplot[onset line] coordinates {(\lcssAon,-1.15) (\lcssAon,1.15)};
  \addplot[end line] coordinates {(\lcssAoff,-1.15) (\lcssAoff,1.15)};
  \addplot[cInk, line width=1.2pt] table[x=ueff, y=y] {\lcssdata/fig3_A_eq_stable.csv};
  \addplot[cInk, densely dashed, line width=0.8pt] table[x=ueff, y=y] {\lcssdata/fig3_A_eq_unstable.csv};
  \draw[flow, cInk] (axis cs:-0.47,-0.55) -- (axis cs:-0.41,-0.55);
  \draw[flow, cInk] (axis cs:-0.41,0.55) -- (axis cs:-0.47,0.55);
  \node[region label, anchor=south west] at (axis cs:-0.555,-0.88) {rest};
  \node[region label, cA, anchor=east] at (axis cs:-0.335,0.78) {spiking};
  \node[bif label, anchor=south east] at (axis cs:\lcssAoff,1.52) {fold of\\cycles};
  \node[bif label, anchor=south west] at (axis cs:\lcssAon,1.52) {subcritical\\Hopf};
  \lcssbist{\lcssAoff}{\lcssAon}{1.33}{1.40}{cA}

\nextgroupplot[lcss diagram, xmin=-0.70, xmax=-0.45, ymin=-1.3, ymax=1.3,
               title={(b) \textcolor{cB}{B}: second-order high-pass, saturation}]
  \fill[cB, fill opacity=0.15] (axis cs:\lcssBoff,-1) rectangle (axis cs:-0.45,1);
  \addplot[cB, line width=1pt] coordinates {(\lcssBoff,1) (-0.45,1)};
  \addplot[cB, line width=1pt] coordinates {(\lcssBoff,-1) (-0.45,-1)};
  \addplot[trajectory] table[x=ueff, y=y] {\lcssdata/fig3_B_trajy.csv};
  \addplot[onset line] coordinates {(\lcssBon,-1.3) (\lcssBon,1.3)};
  \addplot[end line] coordinates {(\lcssBoff,-1.3) (\lcssBoff,1.3)};
  \addplot[cInk, line width=1.2pt] coordinates {(-0.70,-1) (\lcssBon,-1)};
  \draw[flow, cInk] (axis cs:-0.62,-0.7) -- (axis cs:-0.55,-0.7);
  \draw[flow, cInk] (axis cs:-0.55,0.6) -- (axis cs:-0.62,0.6);
  \node[region label, anchor=south west] at (axis cs:-0.695,-0.97) {rest};
  \node[region label, cB, anchor=east] at (axis cs:-0.455,0.78) {spiking};
  \node[bif label, anchor=south east] at (axis cs:\lcssBoff,1.72) {grazing};
  \node[bif label, anchor=south west] at (axis cs:\lcssBon,1.72) {fold of the\\algebraic loop};
  \lcssbist{\lcssBoff}{\lcssBon}{1.51}{1.59}{cB}

\nextgroupplot[lcss diagram, xmin=-0.35, xmax=0.45, ymin=-0.7, ymax=5.3,
               title={(c) \textcolor{cC}{C}: high-pass + slow lag, piecewise linear}]
  \addplot[name path=Cmax, cC, line width=1pt] table[x=ueff, y=ymax] {\lcssdata/fig3_C_cyc_stable.csv};
  \addplot[name path=Cmin, cC, line width=1pt] table[x=ueff, y=ymin] {\lcssdata/fig3_C_cyc_stable.csv};
  \addplot[cC, fill opacity=0.15, draw=none, forget plot] fill between[of=Cmax and Cmin];
  \addplot[trajectory] table[x=ueff, y=y] {\lcssdata/fig3_C_traj.csv};
  \addplot[onset line] coordinates {(\lcssCon,-0.7) (\lcssCon,5.3)};
  \addplot[end line] coordinates {(\lcssCoff,-0.7) (\lcssCoff,5.3)};
  \addplot[cInk, line width=1.2pt] table[x=ueff, y=y] {\lcssdata/fig3_C_eq_stable.csv};
  \addplot[cInk, densely dashed, line width=0.8pt] table[x=ueff, y=y] {\lcssdata/fig3_C_eq_unstable.csv};
  \draw[flow, cInk] (axis cs:-0.15,0.7) -- (axis cs:-0.05,0.7);
  \draw[flow, cInk] (axis cs:-0.05,4.3) -- (axis cs:-0.15,4.3);
  \node[region label, anchor=south west] at (axis cs:-0.345,0.05) {rest};
  \node[region label, cC, anchor=east] at (axis cs:0.44,3.6) {spiking};
  \node[bif label, anchor=south east] at (axis cs:\lcssCoff,6.26) {grazing};
  \node[bif label, anchor=south west] at (axis cs:\lcssCon,6.26) {fold of\\equilibria};
  \lcssbist{\lcssCoff}{\lcssCon}{5.6}{5.7}{cC}

\nextgroupplot[lcss trace, xmax=\lcssAT, ymin=-1.15, ymax=1.15]
  \addplot[cA, line width=0.35pt] table[x=tn, y=y] {\lcssdata/fig3_A_traj.csv};
\nextgroupplot[lcss trace, xmax=\lcssBT, ymin=-1.2, ymax=1.2]
  \addplot[cB, line width=0.35pt] table[x=tn, y=y] {\lcssdata/fig3_B_trace.csv};
\nextgroupplot[lcss trace, xmax=\lcssCT, ymin=-0.7, ymax=5.3]
  \addplot[cC, line width=0.35pt] table[x=tn, y=y] {\lcssdata/fig3_C_traj.csv};

\nextgroupplot[lcss isi, xmax=\lcssAT, xlabel={$t f_c$}, ylabel={rate, amplitude},
    legend columns=4, legend style={at={(1.845,-0.8)}, anchor=north,
      /tikz/every even column/.append style={column sep=9pt}}]
  \addplot[cMuted, only marks, mark=*, mark size=0.8pt, forget plot] table[x=tn, y=amp] {\lcssdata/fig3_A_isi.csv};
  \addplot[cA, only marks, mark=*, mark size=1pt, forget plot] table[x=tn, y=rate] {\lcssdata/fig3_A_isi.csv};
  \addlegendimage{cInk, line width=1.2pt}
  \addlegendentry{rest, stable}
  \addlegendimage{cInk, densely dashed, line width=0.8pt}
  \addlegendentry{equilibrium, unstable}
  \addlegendimage{area legend, fill=cMuted!18, draw=cMuted}
  \addlegendentry{spiking: extrema of the stable cycle}
  \addlegendimage{cTraj, line width=0.9pt}
  \addlegendentry{burst trajectory}
  \addlegendimage{cMuted, densely dashed, line width=0.6pt}
  \addlegendentry{burst onset}
  \addlegendimage{cMuted, densely dotted, line width=0.8pt}
  \addlegendentry{burst end}
  \addlegendimage{only marks, mark=*, mark size=1.3pt, cInk}
  \addlegendentry{rate (color)}
  \addlegendimage{only marks, mark=*, mark size=1.3pt, cMuted}
  \addlegendentry{amplitude (gray)}
\nextgroupplot[lcss isi, xmax=\lcssBT, xlabel={$t/\tau$}]
  \addplot[cMuted, only marks, mark=*, mark size=0.8pt] table[x=tn, y=amp] {\lcssdata/fig3_B_isi.csv};
  \addplot[cB, only marks, mark=*, mark size=1pt] table[x=tn, y=rate] {\lcssdata/fig3_B_isi.csv};
\nextgroupplot[lcss isi, xmax=\lcssCT, xlabel={$t/\tau$}]
  \addplot[cMuted, only marks, mark=*, mark size=0.8pt] table[x=tn, y=amp] {\lcssdata/fig3_C_isi.csv};
  \addplot[cC, only marks, mark=*, mark size=1pt] table[x=tn, y=rate] {\lcssdata/fig3_C_isi.csv};
\end{groupplot}
\end{tikzpicture}

%% file: root.bbl
\begin{thebibliography}{10}

\bibitem{Sepulchre2022}
R.~Sepulchre, ``Spiking control systems,'' {\em Proc. IEEE}, vol.~110, no.~5, pp.~577--589, 2022.

\bibitem{Ribar2021}
L.~Ribar and R.~Sepulchre, ``Neuromorphic control: Designing multiscale mixed-feedback systems,'' {\em IEEE Control Syst. Mag.}, vol.~41, no.~6, pp.~34--63, 2021.

\bibitem{mendolia2026}
L.~Mendolia, C.~Wen, E.~Chicca, G.~Indiveri, R.~Sepulchre, J.-M. Redout\'e, and A.~Franci, ``A neuromodulable current-mode silicon neuron for robust and adaptive neuromorphic systems.'' arXiv:2512.01133 [eess.SY], 2026.

\bibitem{petri2025}
E.~Petri, K.~J.~A. Scheres, E.~Steur, and W.~P. M.~H. Heemels, ``Emulation-based neuromorphic control for the stabilization of {LTI} systems.'' arXiv:2511.11875 [eess.SY], 2025.

\bibitem{Sepulchre2018}
R.~Sepulchre, G.~Drion, and A.~Franci, ``Excitable behaviors,'' in {\em Emerging Applications of Control and Systems Theory}, pp.~269--280, Cham, Switzerland: Springer International Publishing, 2018.

\bibitem{Fyon2023}
A.~Fyon, P.~Sacr\'e, A.~Franci, and G.~Drion, ``Reliable neuromodulation from adaptive control of ion channel expression,'' {\em IFAC-PapersOnLine}, vol.~56, no.~2, pp.~458--463, 2023.

\bibitem{Fyon2026b}
A.~Fyon, A.~Franci, P.~Sacr\'e, and G.~Drion, ``Neuromodulation supports robust rhythmic pattern transitions in degenerate central pattern generators with fixed connectivity.'' arXiv:2604.08312 [math.DS], 2026.

\bibitem{Izhikevich2000}
E.~M. Izhikevich, ``Neural excitability, spiking and bursting,'' {\em Int. J. Bifurcat. Chaos}, vol.~10, no.~6, pp.~1171--1266, 2000.

\bibitem{Franci2014}
A.~Franci, G.~Drion, and R.~Sepulchre, ``Modeling the modulation of neuronal bursting: A singularity theory approach,'' {\em SIAM J. Appl. Dyn. Syst.}, vol.~13, no.~2, pp.~798--829, 2014.

\bibitem{Fyon2024}
A.~Fyon, A.~Franci, P.~Sacr\'e, and G.~Drion, ``Dimensionality reduction of neuronal degeneracy reveals two interfering physiological mechanisms,'' {\em PNAS Nexus}, vol.~3, no.~10, p.~pgae415, 2024.

\bibitem{ErmentroutKopell1986}
G.~B. Ermentrout and N.~Kopell, ``Parabolic bursting in an excitable system coupled with a slow oscillation,'' {\em SIAM J. Appl. Math.}, vol.~46, no.~2, pp.~233--253, 1986.

\bibitem{Ribar2017}
L.~Ribar and R.~Sepulchre, ``Bursting through interconnection of excitable circuits,'' in {\em Proc. IEEE Biomed. Circuits Syst. Conf. (BioCAS)}, pp.~1--4, IEEE, 2017.

\bibitem{Sepulchre2019}
R.~Sepulchre, G.~Drion, and A.~Franci, ``Control across scales by positive and negative feedback,'' {\em Annu. Rev. Control Robot. Auton. Syst.}, vol.~2, no.~1, pp.~89--113, 2019.

\bibitem{Bainier2025}
G.~Bainier and A.~Franci, ``Directional excitability in {Hilbert} spaces,'' in {\em Proc. IEEE Conf. Decis. Control (CDC)}, pp.~33--38, 2025.

\bibitem{Bainier2026_poster}
G.~Bainier, C.~Fernandez~Lorden, A.~Fyon, J.~Adriaens, L.~Mendolia, G.~Drion, P.~Sacr{\'e}, and A.~Franci, ``A two-block model of neuronal excitability.'' Poster presented at Neuromorphic Computing Netherlands 2026, Maastricht, The Netherlands, Oct. 2026.

\bibitem{bainier2block}
G.~Bainier, A.~Fyon, C.~Fernandez~Lorden, and A.~Franci, ``Excitability of high-frequency positive feedback.'' arXiv:2611.06822 [eess.SY], 2026.

\bibitem{lorden2026}
C.~Fernandez~Lorden, J.~Adriaens, A.~Franci, and G.~Bainier, ``Characterization of the frequency-current curve of first-order high-pass neurons.'' arXiv:2611.09508 [eess.SY], 2026.

\bibitem{adriaens2026}
J.~Adriaens, G.~Drion, P.~Sacr\'e, A.~Franci, and G.~Bainier, ``Excitable behaviours of a first-order high-pass neuron model.'' arXiv:2611.13985 [eess.SY], 2026.

\bibitem{Fyon2026ecc}
A.~Fyon, J.~Brandoit, L.~Mendolia, P.~Sacr\'e, G.~Drion, A.~Franci, C.~Fernandez~Lorden, and G.~Bainier, ``Types of bursting with a two-block spiking primitive.'' arXiv:2611.08045 [eess.SY], 2026.

\bibitem{Mees1979}
A.~I. Mees and L.~O. Chua, ``The {Hopf} bifurcation theorem and its applications to nonlinear oscillations in circuits and systems,'' {\em IEEE Trans. Circuits Syst.}, vol.~26, no.~4, pp.~235--254, 1979.

\bibitem{Kuznetsov2004}
Y.~A. Kuznetsov, {\em Elements of Applied Bifurcation Theory}.
\newblock New York, NY: Springer, 3rd~ed., 2004.

\bibitem{Freire1997}
E.~Freire, E.~Ponce, and F.~Torres, ``{Hopf}-like bifurcations in planar piecewise linear systems,'' {\em Publ. Mat.}, vol.~41, no.~1, pp.~135--148, 1997.

\bibitem{Brandoit2026}
J.~Brandoit, D.~Ernst, G.~Drion, and A.~Fyon, ``Fast reconstruction of degenerate populations of conductance-based neuron models from spike times,'' {\em PLoS Comput. Biol.}, vol.~22, no.~5, p.~e1014337, 2026.

\bibitem{Fenichel1979}
N.~Fenichel, ``Geometric singular perturbation theory for ordinary differential equations,'' {\em J. Differ. Equ.}, vol.~31, no.~1, pp.~53--98, 1979.

\bibitem{Pontryagin1960}
L.~S. Pontryagin and L.~V. Rodygin, ``Periodic solution of a system of ordinary differential equations with a small parameter in the terms containing derivatives,'' {\em Dokl. Akad. Nauk SSSR}, vol.~132, no.~3, pp.~537--540, 1960.

\bibitem{diBernardo2008}
M.~di~Bernardo, C.~J. Budd, A.~R. Champneys, and P.~Kowalczyk, {\em Piecewise-smooth Dynamical Systems: Theory and Applications}.
\newblock London: Springer, 2008.

\bibitem{Fyon2026a}
A.~Fyon and G.~Drion, ``Activity-dependent neuromodulation and calcium homeostasis cooperate to produce robust and modulable neuronal function,'' {\em PLoS Comput. Biol.}, vol.~22, no.~4, p.~e1014177, 2026.

\end{thebibliography}
